\documentclass[a4paper, cleveref, autoref, thm-restate, numberwithinsect]{lipics-v2021}
\usepackage{mathtools}
\usepackage{physics}
\usepackage{graphicx}
\usepackage[dvipsnames, table]{xcolor}
\usepackage{cite}
\usepackage{bm}
\usepackage{booktabs}
\usepackage{diagbox}
\usepackage{MnSymbol}
\usepackage{complexity}
\usepackage{subcaption}
\usepackage{tabularx}
\usepackage{thm-restate}
\usepackage[capitalise, noabbrev]{cleveref}
\hideLIPIcs
\nolinenumbers

\newcommand{\N}{\mathbb{N}}
\newcommand{\setmid}{\ensuremath{\; \colon \;}}
\DeclarePairedDelimiterX\set[1]\lbrace\rbrace{\def\given{\setmid}#1}

\DeclarePairedDelimiter\floor\lfloor\rfloor
\DeclarePairedDelimiter\gen<>%
\DeclareMathOperator{\inner}{int}
\DeclareMathOperator{\ext}{ext}

\DeclareMathOperator{\crs}{cr}

\newcommand{\rdraw}{\mathcal{R}}
\newcommand{\bdraw}{\mathcal{B}}
\newcommand{\cdraw}{\mathcal{C}}

\DeclareMathOperator{\crw}{cross}

\newcommand{\crossrb}[3]{\operatorname{cross}(#1, #2, #3)}

\newcommand{\lab}[1]{\textnormal{\texttt{#1}}}
\newcommand{\factor}[1]{\lab{#1}}

\newcommand{\negf}[1]{\factor{#1}^{\mathord{-}}}
\newcommand{\posf}[1]{\factor{#1}^{+}}
\newcommand{\pnfac}[1]{\factor{#1}^{\pm}}

\newcommand{\enumstyle}[1]{%
	\textcolor{lipicsGray}{\sffamily\bfseries\upshape\mathversion{bold}{#1}}%
}

\definecolor{signalblue1}{rgb}{0.227,0.463,0.941}
\definecolor{red0}{rgb}{1,0.192,0.075}
\definecolor{red0shade20}{RGB}{237,198,192}
\definecolor{darkred}{RGB}{175,31,12}
\definecolor{darkredshade20}{RGB}{223,165,157}
\definecolor{gray1}{gray}{0.301}
\definecolor{gray2}{gray}{0.596}
\definecolor{gray3}{gray}{0.89}

\newsavebox{\imagebox}

\newtheorem{question}[theorem]{Question}
\crefname{question}{Question}{Questions}
\Crefname{question}{Question}{Questions}

\title{Reconfiguration of Plane Drawings by Edge Redrawing}
\author{Miriam Goetze}{Karlsruhe Institute of Technology, Germany}{miriam.goetze@kit.edu}{https://orcid.org/0000-0001-8746-522X}{funded by the Deutsche Forschungsgemeinschaft (DFG, German Research Foundation) -- 520723789}

\author{Anouk Sommer}{Karlsruhe Institute of Technology, Germany}{anouk.sommer@student.kit.edu}{https://orcid.org/0009-0006-1366-4377}{}

\author{Torsten Ueckerdt}{Karlsruhe Institute of Technology, Germany}{torsten.ueckerdt@kit.edu}{https://orcid.org/0000-0002-0645-9715}{}

\authorrunning{M. Goetze, A. Sommer and T. Ueckerdt}


\nolinenumbers

\begin{document}

\maketitle

\begin{abstract}
    Suppose~$G$ is a planar graph and~$\rdraw$ and $\bdraw$ are two plane drawings of~$G$ with the vertices at the same positions.
    Is there a sequence~$\rdraw_1, \rdraw_2, \dots, \rdraw_t$ of plane drawings of~$G$ with~$\rdraw_1 = \rdraw$ and~$\rdraw_t = \bdraw$ such that for $i=1,\ldots,t-1$ drawing~$\rdraw_{i+1}$ is obtained from~$\rdraw_i$ by redrawing a single edge?
    Such a redrawing sequence does not always exist, even if~$G$ is a matching on two edges.
    Recent investigations [\textit{ACM Transactions on Algorithms}, 2025.] yield a linear-time algorithm to find a redrawing sequence (or decide that no such sequence exists) in the case that~$G$ is a matching.
    Generalizing their approach from matchings to arbitrary planar graphs, we provide a simple criterion which yields an elegant linear-time algorithm for deciding for any two drawings of any planar graph whether a redrawing sequence exists.
\end{abstract}

\section{Introduction}

\begin{figure}
    \centering
    \includegraphics[page=1]{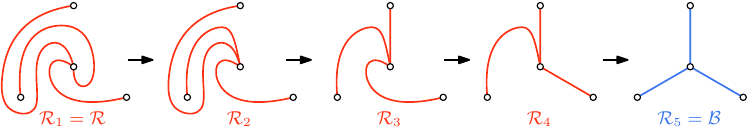}
    \caption{Redrawing sequence $\rdraw_1,\ldots,\rdraw_5$ showing that $\rdraw = \rdraw_1$ can be reconfigured into $\bdraw = \rdraw_5$.}
    \label{fig:redrawing-examples}
\end{figure}

Very recently, a set of authors~\cite{brandReroutingCurvesSurfaces2026} introduced the following problem of reconfiguring crossing-free drawings of graphs.
Suppose we are given a plane drawing $\Gamma$ of some (planar) graph $G$.
That is, vertices of $G$ are points in $\mathbb{R}^2$ and edges of $G$ are drawn as pairwise non-crossing curves in $\mathbb{R}^2$ (connecting the respective endpoints of the edge).
We can obtain a second plane drawing $\Gamma'$ by choosing an edge $e = uv$ in $G$, removing the curve $\Gamma(e)$ for $e$ in $\Gamma$, and inserting a new curve $\Gamma'(e)$ between $u$ and $v$ so that the result is again a plane drawing~$\Gamma'$ of~$G$.
In other words, $\Gamma'$ is obtained from $\Gamma$ by redrawing the edge $e$; and this procedure is called a \emph{redrawing step}.
See \cref{fig:redrawing-examples} for some illustrating examples.
Redrawing steps change neither the graph $G$ nor the positions of the vertices in $G$.
However, redrawing an edge $e=uv$ may change the combinatorial embedding at $u$ and/or $v$, i.e., the cyclic order of incident edges around these vertices.
For example, this happens in \cref{fig:redrawing-examples} when $\rdraw_3$ is obtained from $\rdraw_2$.

The reconfiguration problem then asks whether a given starting drawing $\rdraw$ of $G$ can be transformed into a given target drawing $\bdraw$ of $G$ by a sequence of redrawing steps.
It is convenient to think of $\rdraw$ as the red drawing and $\bdraw$ as the blue drawing of $G$, and we shall use these colors throughout.
More formally, a reconfiguration of $\rdraw$ into $\bdraw$ is a sequence $\rdraw_1,\ldots,\rdraw_t$ of plane drawings of $G$ such that $\rdraw_1 = \rdraw$, $\rdraw_t = \bdraw$, and for each $i \in\{1,\ldots,t-1\}$, drawing $\rdraw_{i+1}$ is obtained from $\rdraw_i$ by a single redrawing step.
In other words, the drawings $\rdraw_i$ and $\rdraw_{i+1}$ coincide on all but one edge of $G$.
For example, \cref{fig:redrawing-examples} shows how to reconfigure the red drawing of $K_{1,3}$ into the blue drawing.
Note that it may be necessary to redraw the same edge of $G$ multiple times in order to reconfigure $\rdraw$ into $\bdraw$.
This is for instance the case (like in \cref{fig:redrawing-examples}) when every blue edge $\bdraw(e)$ is crossed by some red edge $\rdraw(e')$ with $e \neq e'$.
Further note that there are instances, see \cref{fig:none_reconfigurable} for an example, where $\rdraw$ cannot be reconfigured into $\bdraw$, even when $G$ consists of only two edges.

Motivated by linkages in plane graphs, the reconfiguration problem for matchings (i.e., when the graph $G$ is a matching) was introduced in 2025~\cite{ItoRerouting2025}.
The authors give a polynomial-time algorithm to decide whether two plane drawings $\rdraw$ and $\bdraw$ of a matching $G$ (with the same vertex positions) can be reconfigured into each other.
They do so by giving a local condition for every edge $e$ of $G$ depending on how the edges in $\rdraw$ cross $\bdraw(e)$.
They show that $\rdraw$ can be reconfigured into $\bdraw$ if and only if every edge in $G$ meets this local condition.
As these conditions are easy to check, this gives a polynomial-time decision algorithm.

In 2026, another set of authors~\cite{brandReroutingCurvesSurfaces2026} considered the reconfiguration of crossing-free drawings (with the same vertex positions) of graphs on the torus and other higher-genus surfaces.
In particular, they showed that when $G$ is a forest, every two crossing-free drawings of $G$ on the torus can be reconfigured into each other, thereby answering a question of~\cite{ItoRerouting2025}.

In this paper we consider the reconfiguration problem for crossing-free drawings in the plane, but for arbitrary planar graphs $G$.
We generalize the above-mentioned local conditions from~\cite{ItoRerouting2025} to graphs that are not just matchings.
We show that these local conditions (the precise definition is given in \cref{sec:preliminaries} below) are again necessary and sufficient.

\begin{restatable}{theorem}{charComponentsOfFlipGraph}
	\label{thm:char-comp-flip-graph}
	Let~$\rdraw$ and~$\bdraw$ be two plane drawings of a planar graph~$G$ (with the same vertex positions).
	Then drawing~$\rdraw$ can be reconfigured into~$\bdraw$ if and only if $\rdraw$ is $\bdraw$-local.
\end{restatable}

It is easy to check whether $\rdraw$ is $\bdraw$-local using a simple greedy traversal of $\bdraw(e)$ for every edge $e$.
Thus, given the planarization of the union of~$\rdraw$ and~$\bdraw$, \cref{thm:char-comp-flip-graph} gives a linear-time algorithm to decide whether $\rdraw$ can be reconfigured into $\bdraw$; cf.~\cref{cor:polytime}.
In fact, we also find a redrawing sequence $\rdraw_1,\ldots,\rdraw_t$ with $\rdraw_1 = \rdraw$ and $\rdraw_t = \bdraw$ if it exists; cf.~\cref{cor:compute_redrawing_sequence}.

\smallskip

In \cref{sec:preliminaries} we introduce notation for drawings and reconfiguration problems, as well as the central concepts for reconfigurations of drawings, which include crossing words and the local condition underlying~\cref{thm:char-comp-flip-graph}.
In doing so, we also prove some preliminary properties of drawings and crossing words in \cref{sec:preliminaries}.
We prove our main results in \cref{sec:redrawing-planar-graphs}, and close with some discussion and open problems in \cref{sec:discussion}.

\section{Preliminaries}
\label{sec:preliminaries}

\subparagraph*{Drawings.}
If not specified otherwise, the graphs~$G$ we consider are finite and contain neither loops nor parallel edges and each vertex is assigned a fixed (distinct) position in the plane. 
A plane drawing of such a graph~$G$ consists of curves that may only meet in their endpoints and respects the vertex positions of~$G$.
Let~$\rdraw,\bdraw$ be two plane drawings of the same graph~$G$.
We always assume $\rdraw(v) = \bdraw(v)$ for all $v \in V(G)$.

Putting the drawings~$\rdraw$ and~$\bdraw$ on top of each other creates a (not necessarily plane or simple) drawing~$\Gamma(\rdraw,\bdraw)$ of the non-simple graph obtained from~$G$ by introducing a parallel copy for every edge.
See \cref{fig:ex_reconfiguration} for an example.
Note that in~$\Gamma(\rdraw,\bdraw)$ no three edges may intersect at the same point as $\rdraw$ and~$\bdraw$ are both plane drawings.
It will be convenient to assume that any two curves~$\rdraw(r)$ and~$\bdraw(b)$ with $r,b \in E(G)$ either coincide or share only finitely many points.
We further assume that any two curves that do not coincide may cross but do not touch.
That is, if~$\rdraw(r) \neq \bdraw(b)$, then the cyclic order around each inner common point $p \in \rdraw(r) \cap \bdraw(b)$ is $\rdraw(r),\bdraw(b),\rdraw(r),\bdraw(b)$.
In particular, in~$\Gamma(\rdraw,\bdraw)$ edges may cross several times, adjacent edges may cross, and for every edge~$e \in E(G)$ also $\rdraw(e)$ and~$\bdraw(e)$ may cross.

For an edge~$e \in E(G)$ and points~$p,p' \in \rdraw(e)$ we call the subcurve of~$\rdraw(e)$ starting in~$p$ and ending in~$p'$ its \emph{$p$-$p'$-subcurve}.
Further, we denote the number of crossings in~$\Gamma(\rdraw,\bdraw)$ by~$\crs(\rdraw,\bdraw)$.
\begin{figure}
	\centering
	\begin{subfigure}{0.37\textwidth}
		\includegraphics[page=2]{figures/ex_configurations.pdf}
		\caption{
			\begin{align*}
			\crossrb{a}{\rdraw_1}{\bdraw} &= \posf{b} \negf{a} \posf{a} \negf{b} \posf{b} \negf{a}\\ [\crossrb{a}{\rdraw_1}{\bdraw}] &= [\posf{b} \negf{a}]
			\end{align*}}
	\end{subfigure}\hfill
	\begin{subfigure}{0.34\textwidth}
		\includegraphics[page=3]{figures/ex_configurations.pdf}
		\caption{
			\begin{align*}
				\crossrb{a}{\rdraw_2}{\bdraw} &= \posf{b}  \negf{b}  \posf{b}\\
				[\crossrb{a}{\rdraw_2}{\bdraw}] &= [\posf{b}]
			\end{align*}
		}
	\end{subfigure}\hfill
	\begin{subfigure}{0.25\textwidth}
		\includegraphics[page=4]{figures/ex_configurations.pdf}
		\caption{
			\begin{align*}
				\crossrb{a}{\rdraw_3}{\bdraw} &= \varepsilon\\
				[\crossrb{a}{\rdraw_3}{\bdraw}] &= [\varepsilon]
			\end{align*}
		}
	\end{subfigure}
	\caption{Drawing two plane drawings~$\rdraw_i$ (\textcolor{darkred}{$\blacksquare$} and \textcolor{red0}{$\blacksquare$}) and~$\bdraw$ (\textcolor{signalblue1}{$\blacksquare$}) of the path on two edges~$a$,$b$ on top of each other results in a  drawing~$\Gamma(\rdraw_i,\bdraw)$. Note that $\rdraw_{i+1}$ can be obtained from $\rdraw_i$ in a single redrawing step. As the drawing~$\Gamma(\rdraw_3,\bdraw)$ is crossing-free, $\rdraw_3$ is clearly reconfigurable into~$\bdraw$. Orienting the edges from left to right endpoint yields the specified crossing words~$\crossrb{a}{\rdraw_i}{\bdraw}$ which correspond to the elements $[\crossrb{a}{\rdraw_i}{\bdraw}]$ in the free group~$\gen{a,b}$. The specified representatives are reductions of the crossing words.}
	\label{fig:ex_reconfiguration}
\end{figure}

\subparagraph*{Reconfiguration.}
Consider a planar (simple) graph~$G$ with fixed vertex positions and let~$\rdraw,\bdraw$ be two plane drawings of~$G$.
We say that~$\bdraw$ can be obtained from~$\rdraw$ in a single \emph{redrawing step} if there exists an edge~$uv \in E(G)$ such that $\rdraw-\rdraw(uv) = \bdraw - \bdraw(uv)$.
If~$\bdraw$ can be obtained from~$\rdraw$ by iteratively applying redrawing steps, we say that $\rdraw$ can be reconfigured into~$\bdraw$, see \cref{fig:redrawing-examples} for an example.

\subparagraph*{Crossing Words.} 
Let~$\rdraw,\bdraw$ be two plane drawings of the same graph~$G$ and fix an arbitrary orientation of the edges of~$G$.
We call edges of~$\rdraw$ \emph{red}, and edges of~$\bdraw$ \emph{blue}.
Recall that we assume $\rdraw(v) = \bdraw(v)$ for all $v \in V(G)$.
Consider all crossings in $\Gamma(\rdraw,\bdraw)$ on an (oriented) blue edge~$\bdraw(b)$ with $b \in E(G)$.
Each such crossing corresponds to a red edge~$\rdraw(r)$ with $r \in E(G)$ (possibly~$r = b$).
According to their orientations,~$\rdraw(r)$ crosses~$\bdraw(b)$ either from left to right or from right to left.
We denote the former case (from left to right) by a \emph{factor}~$\posf{r}$, and the latter case (from right to left) by a \emph{factor}~$\negf{r}$.
The \emph{crossing word}~$\crossrb{b}{\rdraw}{\bdraw}$ of the edge~$b \in E(G)$ is the sequence of factors on~$\bdraw(b)$ in the order of their occurrence, see \cref{fig:ex_reconfiguration} for an example.
When~$\rdraw$ and~$\bdraw$ are clear from context, we only write $\crw(b)$.
If $\rdraw(b)$ and~$\bdraw(b)$ coincide, then the blue edge~$\bdraw(b)$ is crossed by no red edge, that is~$\crw(b)$ is the empty word~$\varepsilon$.

The word~$\crw(b)$ corresponds to an element~$[\crw(b)]$ of the \emph{free group}~$\gen{E(G)}$ with generating set~$E(G)$.
The elements of~$\gen{E(G)}$ are equivalence classes~$[w]$ of words~$w$ over the alphabet~$\set{\posf{e},\negf{e} \given e \in E(G)}$.
We write $\pnfac{e}$ for an element that is either $\posf{e}$ or $\negf{e}$.
The group operation is the concatenation of words; the inverse of an element $\posf{e}$ with $e \in E(G)$ is the element~$\negf{e}$.
Reducing a word~$w$ consists of iteratively deleting substrings~$\negf{e}\posf{e}$ or $\posf{e}\negf{e}$ in~$w$ until~$w$ cannot be further reduced.
We call the obtained word the \emph{reduction of~$w$}, see \cref{fig:ex_reconfiguration} for examples. 
Two words are equivalent if their reductions are the same.
This is well defined: the reduction is independent of the order in which such substrings are deleted.
\begin{observation}[folklore]
	If~$w$ is a crossing word and $x,y$ are reductions of~$w$, then $x$ and~$y$ are the same word.
\end{observation}
\begin{proof}
	In a single reduction step, exactly two factors are deleted. 
	We prove the claim by induction on the length of~$w$.
	If $w = \varepsilon$, we clearly have $x = y$, and the same holds if~$w$ consists of a single factor.
	Suppose~$w$ consists of~$k \geq 2$ factors and has two reductions~$x,y$, and suppose reductions are unique for every word of length at most~$k-1$.
	Write $w = \pnfac{w}_1 \dots \pnfac{w}_k$.
	Suppose to obtain~$x$ (respectively~$y$), the first reduction step consists of deleting factors $\pnfac{w}_i\pnfac{w}_{i+1}$ (respectively $\pnfac{w}_j\pnfac{w}_{j+1}$) and let~$w_x$ (respectively~$w_y$) be the resulting word.
	We may assume~$i \leq j$.
	If~$i=j$, we obtain $x = y$ by induction.
	If~$i+1=j$, we have $\pnfac{w}_i\pnfac{w}_{i+1} \pnfac{w}_{i+2} = \posf{a} \negf{a} \posf{a}$ or $\pnfac{w}_i\pnfac{w}_{i+1} \pnfac{w}_{i+2} = \negf{a} \posf{a} \negf{a}$ for some~$a \in E(G)$.
	Note that independent of whether we apply the first reduction step of~$x$ or~$y$, we obtain the same word and the claim follows by induction.
	If~$i+1<j$, the two reduction steps are independent.
	Let~$z$ be a reduction of the word resulting from applying both reduction steps.
	Note that~$z$ and~$y$ (respectively~$z$ and~$x$) are both reductions of~$w_y$ (respectively~$w_z$).
	By induction, we have~$y=z$ and $z=x$, i.e., $x = y$.
\end{proof}
For an edge~$b \in E(G)$ let the \emph{closed neighborhood}~$N[b]$ consist of all edges of~$G$ that share at least one endpoint with~$b$.
We call $\crossrb{b}{\rdraw}{\bdraw}$ \emph{local} if~$[\crw(b)] \in \gen{N[b]}$, that is, all factors of the reduction of~$\crw(b)$ correspond to crossings of~$\bdraw(b)$ with~$\rdraw(e)$ for edges~$e \in N[b]$.
If every edge~$b \in E(G)$ is local, we say that the drawing~$\rdraw$ is \emph{$\bdraw$-local}.
All drawings~$\rdraw_i$ in \cref{fig:ex_reconfiguration} are $\bdraw$-local, and each can be reconfigured into~$\bdraw$.
Yet, none of the drawings~$\rdraw_i$ in \cref{fig:none_reconfigurable} is $\bdraw$-local.
In fact, they cannot be reconfigured into $\bdraw$:
\begin{figure}
	\centering
	\begin{subfigure}{0.4\textwidth}
		\centering
		\includegraphics[page=5]{figures/ex_configurations.pdf}
		\caption{
		\begin{align*}
			\crossrb{a}{\rdraw_1}{\bdraw} &= \posf{b}\posf{a}\posf{a}\posf{a} \\
			[\crossrb{a}{\rdraw_1}{\bdraw}] &= [\posf{b}\posf{a}\posf{a}\posf{a}]
		\end{align*}
		}
	\end{subfigure}
	\begin{subfigure}{0.4\textwidth}
		\centering
		\includegraphics[page=6]{figures/ex_configurations.pdf}
		\caption{
			\begin{align*}
				\crossrb{a}{\rdraw_2}{\bdraw} &= \posf{b} \\
				[\crossrb{a}{\rdraw_2}{\bdraw}] &= [\posf{b}]
			\end{align*}
		}
	\end{subfigure}
	\caption{Plane drawings~$\rdraw_i$ (\textcolor{darkred}{$\blacksquare$} and \textcolor{red0}{$\blacksquare$}) and $\bdraw$ (\textcolor{signalblue1}{$\blacksquare$}) of a matching on two edges~$a$ and~$b$. 
		The drawing~$\rdraw_2$ can be obtained from~$\rdraw_1$ in a single redrawing step.
		However, neither~$\rdraw_1$ nor~$\rdraw_2$ can be reconfigured into~$\bdraw$.}
	\label{fig:none_reconfigurable}
\end{figure}

\begin{theorem}[{Ito, Iwamasa, Kakimura, Kobayashi, Maezawa, Nozaki, Okamoto and Ozeki \cite[Theorem~3.1]{ItoRerouting2025}}]
	Let~$\rdraw$ and~$\bdraw$ be two plane drawings of a matching~$M$ (with fixed vertex positions).
	The drawing~$\rdraw$ can be reconfigured into~$\bdraw$ if and only if for every edge~$e \in E(M)$, we have
	$[\crossrb{e}{\rdraw}{\bdraw} ] \in \gen{e}$.
\end{theorem}

\subparagraph*{Lenses.}
Let~$\rdraw$ and~$\bdraw$ be two plane drawings of a graph~$G$.
Let~$e,e' \in E(G)$ be two edges with $\rdraw(e) \neq \bdraw(e')$ which share points $p,p'$ in the plane.
The points~$p,p'$ correspond to crossings or vertices of~$\Gamma(\rdraw,\bdraw)$.
If both~$p$ and~$p'$ are crossings, we assume that one corresponds to a factor~$\posf{e}$, the other to a factor~$\negf{e}$ in $\crossrb{e'}{\rdraw}{\bdraw}$.
If the $p$-$p'$-subcurves~$s$ of~$\rdraw(e)$ and~$s'$ of~$\bdraw(e')$ bound a region~$L$ whose boundary is a simple closed Jordan curve (i.e., a simple cycle in the planarization of~$\Gamma(\rdraw,\bdraw)$), we call~$L$ a \emph{lens}, see \cref{subfig:lenses}.
The points $p$ and $p'$ are called the \emph{poles} of $L$.
We denote the interior of~$L$ by~$\inner(L)$.
We call a $p$-$p'$-subcurve~$s$ of $\rdraw(e)$ (respectively $\bdraw(e')$) a \emph{segment} if it contains no crossings of~$\Gamma(\rdraw,\bdraw)$ in its interior. 
That is, $p$ and~$p'$ are the only points on~$s$ which may be crossings.
The lens~$L$ is called \emph{$\rdraw$-uncrossed} if the subcurve~$s'$ of~$\bdraw(e')$ is a segment, i.e., there are no crossings on the boundary of~$L$ with~$\rdraw$ except possibly in~$p$ and~$p'$, see \cref{fig:R-uncrossed}.
If both subcurves~$s,s'$ forming the boundary of the lens~$L$ are segments, we call~$L$ \emph{uncrossed}, see \cref{fig:lenses_pseudo-differ} for examples.
\begin{figure}
	\centering
	\begin{subfigure}{0.4\textwidth}
		\includegraphics[page=10]{figures/ex_configurations.pdf}
		\caption{}
		\label{subfig:lenses}
	\end{subfigure}
	\begin{subfigure}{0.4\textwidth}
		\includegraphics[page=11]{figures/ex_configurations.pdf}
		\caption{}
		\label{subfig:pseudodiffer}
	\end{subfigure}
	\caption{ 
	(\subref{subfig:lenses}) Two plane drawings~$\rdraw$ (\textcolor{darkred}{$\blacksquare$} and \textcolor{red0}{$\blacksquare$}) and~$\bdraw$ (\textcolor{signalblue1}{$\blacksquare$}) of a path on two edges~$a$ and~$b$. 
	Two uncrossed lenses (\textcolor{gray2}{$\blacksquare$}) of the drawing~$\Gamma(\rdraw,\bdraw)$ and a lens~(\textcolor{gray3}{$\blacksquare$}) that is not $\rdraw$-uncrossed  are highlighted. Note in particular that there are lenses with vertices on their boundary. (\subref{subfig:pseudodiffer}) Switching on the uncrossed lens~$L$, we obtain the drawing~$\rdraw_L$ (\textcolor{darkred}{$\blacksquare$} and \textcolor{red0}{$\blacksquare$}) from~$\rdraw$, i.e., $\rdraw$ and~$\rdraw_L$ pseudo-differ.}
	\label{fig:lenses_pseudo-differ}
\end{figure}

\begin{lemma}[folklore]
	\label{lem:existence_uncrossed_lens}
	Let~$\rdraw$ and~$\bdraw$ be two plane drawings of a graph~$G$ and let~$e \in E(G)$.
	If~$\rdraw(e)$ and~$\bdraw(e)$ do not coincide, then their union~$\Gamma(e)$ contains an uncrossed lens.
\end{lemma}
\begin{proof}
	As the curves $\rdraw(e)$ and~$\bdraw(e)$ do not coincide, they only share finitely many points.
	Their union~$\Gamma(e)$ is a closed curve, which may self-intersect.
	Note that no region of~$\Gamma(e)$ is an \emph{embedded $1$-gon}, i.e., a region whose boundary is a simple closed Jordan curve consisting of exactly one segment.
	Indeed, an embedded $1$-gon would imply that $e$ is a loop or that~$\rdraw(e)$ or~$\bdraw(e)$ self-intersect, a contradiction to~$\rdraw$ and~$\bdraw$ being plane.
	A well-known result from topology \cite[Theorem~1]{hassIntersectionsCurvesSurfaces1985} implies that~$\Gamma(e)$ contains an uncrossed lens\footnote{The exact statement we reference here is that every self-intersecting closed curve that is \emph{homotopic} to a closed curve with no crossings (which is always true for closed curves in the plane) contains an embedded $1$- or $2$-gon. An embedded $2$-gon is a region bounded by exactly two segments, i.e., an uncrossed lens.}.
\end{proof}
Given a finite set~$\cdraw$ of curves, we say that a curve~$c \in \cdraw$ \emph{closely follows} a curve~$c' \in \cdraw$ if each curve in~$\cdraw$ crossing one of~$c,c'$ immediately afterwards crosses the other.
Suppose the union of $\rdraw(e)$ and~$\bdraw(e')$ with~$e,e' \in E(G)$ contains a lens~$L$ whose boundary consists of subcurves~$s$ and~$s'$ belonging to $\rdraw(e)$ and~$\bdraw(e')$ respectively.
Suppose~$L$ is~$\rdraw$-uncrossed.
Let~$\rdraw_L$ be the drawing obtained from~$\rdraw$ by redrawing~$e$ such that
\begin{itemize}
	\item $\rdraw_L(e)$ shares no inner point with~$\rdraw(e)$, and 
	\item $\rdraw_L(e)$ closely follows~$\rdraw(e)$ up to the boundary of~$L$, then closely follows the subcurve~$s'$ of~$\bdraw(e')$, and finally closely follows~$\rdraw(e)$ up to its endpoint.
\end{itemize}
See \cref{fig:lenses_pseudo-differ} for an example where~$L$ is uncrossed and \cref{fig:R-uncrossed} for an example where~$L$ is not.
We say that~$\rdraw_L$ is obtained from~$\rdraw$ by \emph{switching on~$L$}.
Note in particular that~$\rdraw$ and~$\rdraw_L$ do not cross and the region bounded by~$\rdraw(e)$ and~$\rdraw_L(e)$ is an uncrossed lens in~$\Gamma(\rdraw,\rdraw_L)$.
Nevertheless, the initial lens~$L$ need not be uncrossed in~$\Gamma(\rdraw,\bdraw)$: there can be crossings in the interior of the curve~$s$ with~$\bdraw$.
If~$L$ is uncrossed and~$e = e'$, we say that~$\rdraw$ and~$\rdraw_L$ \emph{pseudo-differ} in the edge~$e$.

\begin{observation}
	\label{obs:prop_swichting_on_lens}
	Let~$\rdraw$ and~$\bdraw$ be two plane drawings of a graph~$G$.
	Let~$L$ be an $\rdraw$-uncrossed lens in~$\Gamma(\rdraw,\bdraw)$.
	The drawing~$\rdraw_L$ that is obtained from~$\rdraw$ by switching on~$L$ is a plane drawing of~$G$.
	If there is a crossing on the boundary of~$L$, then $\crs(\rdraw,\bdraw) > \crs(\rdraw_L,\bdraw)$. 
    Given a planarization of~$\Gamma(\rdraw,\bdraw)$, the drawing~$R_L$ can be computed in polynomial time.
\end{observation}

Note that we may have $\crs(\rdraw,\bdraw) > \crs(\rdraw_L,\bdraw) + 2$ if the lens~$L$ is not uncrossed, see \cref{subfig:R-uncrossed} for an example.

\begin{lemma}
	\label{lem:seq_differ_uncrossed_lens}
	Let~$\rdraw$ and~$\rdraw'$ be two plane drawings of a graph~$G$.
	Suppose~$\rdraw'$ can be obtained from~$\rdraw$ by redrawing a single edge~$e$.
	Then there exists a sequence~$\rdraw_1, \rdraw_2, \dots, \rdraw_t$ of plane drawings of~$G$ such that $\rdraw_1 = \rdraw$, $\rdraw_t = \rdraw'$, and for every~$i \in \set{1,\dots,t-1}$ the drawings~$\rdraw_i$ and~$\rdraw_{i+1}$ pseudo-differ in~$e$. 
\end{lemma}
\begin{proof}
	Set~$\rdraw_1 = \rdraw$.
	Assume we have already constructed drawings~$\rdraw_1, \dots, \rdraw_i$ such that for every~$j$ with $1 \leq j \leq i-1$
	\begin{itemize}
		\item $\rdraw_j$ and~$\rdraw_{j+1}$ pseudo-differ in~$e$, and 
		\item $\crs(\rdraw_j,\rdraw') > \crs(\rdraw_{j+1},\rdraw')$.
	\end{itemize}
	If~$\rdraw_{i}$ and~$\rdraw'$ do not cross, we set~$\rdraw_{i+1}=\rdraw'$ and are done as~$\rdraw_i$ and~$\rdraw'$ pseudo-differ in the edge $e$.
	Otherwise, consider the drawing~$\Gamma(\rdraw_i,\rdraw')$ that is the union of~$\rdraw_i$ and~$\rdraw'$. 
	As $\rdraw(e') = \rdraw'(e')$ for all $e' \in E(G-e)$, there exists an uncrossed lens~$L$ in~$\Gamma(\rdraw_i,\rdraw')$ formed by subcurves of~$\rdraw_i(e)$ and~$\rdraw'(e)$ by \cref{lem:existence_uncrossed_lens}.
	Let~$\rdraw_{i+1}$ be obtained from~$\rdraw_i$ by switching on~$L$. 
	Clearly, $\rdraw_i$ and~$\rdraw_{i+1}$ pseudo-differ in~$e$.
	By \cref{obs:prop_swichting_on_lens}, the dra\-wing~$\rdraw_{i+1}$ is a plane drawing of~$G$ and~$\crs(\rdraw_{i},\rdraw') > \crs(\rdraw_{i+1},\rdraw')$.
	
	As we reduce the number of crossings between~$\rdraw_i$ and~$\rdraw'$ by at least one in each step, after a finite number~$t$ of steps we have~$\rdraw_t = \rdraw'$.
\end{proof}

\section{Redrawing Planar Graphs}
\label{sec:redrawing-planar-graphs}

In this section we prove our main result \cref{thm:char-comp-flip-graph}, namely that a drawing $\rdraw$ of $G$ can be reconfigured into drawing $\bdraw$ of $G$ if and only if $\rdraw$ is $\bdraw$-local.
We start with a lemma that we use later to show that $\rdraw$ being $\bdraw$-local is indeed necessary.

\begin{lemma}
	\label{lem:redraw_lens}
	Let~$\rdraw,\rdraw'$ and $\bdraw$ be three plane drawings of a graph~$G$.
	Suppose $\rdraw'$ and~$\rdraw$ pseudo-differ in an edge~$e$.
	If $\rdraw$ is $\bdraw$-local, then so is $\rdraw'$.
\end{lemma}
\begin{proof}
	Let~$e = uv$ be the edge in which~$\rdraw$ and~$\rdraw'$ differ.
	Consider the uncrossed lens~$L$ in~$\Gamma(\rdraw,\rdraw')$ formed by~$\rdraw(e)$ and~$\rdraw'(e)$. 
	Let $\inner(L)$ denote the interior and~$\ext(L)$ the exterior of~$L$.
	No edge of $\rdraw-\rdraw(e) = \rdraw' - \rdraw'(e)$ crosses the boundary of~$L$.
	Thus, the edges of~$G-e$ are partitioned into~$I = \set{a \in E(G-e) \given \rdraw(a) \subseteq \inner(L)}$ and $O = \set{a \in E(G-e) \given \rdraw(a) \subseteq \ext(L)}$.
	Possibly reorienting the edge~$e$, we may assume that a crossing~$c$ between~$\rdraw(e)$ and any edge~$\bdraw(b)$ that enters the interior of~$L$ at~$c$ corresponds to a factor~$\posf{e}$ in $\crossrb{b}{\rdraw}{\bdraw}$, and that a crossing~$c'$ between~$\rdraw'(e)$ and any edge~$\bdraw(b)$ that enters the interior of~$L$ at~$c'$ corresponds to a factor~$\negf{e}$ in $\crossrb{b}{\rdraw'}{\bdraw}$.
	We define a group homomorphism~$h\colon \gen{E(G)} \to \gen{E(G)}$ by defining it on its generators:
	\begin{align*}
		h(\pnfac{a}) =
		\begin{cases}
			\pnfac{a}, &\text{$a = e$ or $a \in O$},\\ 
			\negf{e} \pnfac{a} \posf{e}, & a \in I.
		\end{cases}
	\end{align*}
	Consider an (oriented) edge~$b=xy \in E(G)$ and let $c_x$ and~$c_y$ be the first and last crossing of~$\rdraw$ on~$\bdraw(b)$ respectively (if there are no crossings, set $c_x = y$ and $c_y = x$).
	We say that $\bdraw(b)$ starts (ends) in~$L$ if the $x$-$c_x$-subcurve of~$\bdraw(b)$ (the $c_y$-$y$-subcurve) lies completely in $\inner(L)$, see \cref{fig:switch_on_lens}.

	Now we claim that
	\begin{enumerate}[(i)]
		\item\label{itm:type4:start_end} if~$\bdraw(b)$ starts and ends in~$\inner(L)$, then $[\crossrb{b}{\rdraw'}{\bdraw}] = [\posf{e}h(\crossrb{b}{\rdraw}{\bdraw})\negf{e}]$,
		\item\label{itm:type4:start_not_end} if~$\bdraw(b)$ starts but does not end in~$\inner(L)$, then $[\crossrb{b}{\rdraw'}{\bdraw}] = [\posf{e}h(\crossrb{b}{\rdraw}{\bdraw})]$,
		\item\label{itm:type4:end_not_start} if~$\bdraw(b)$ ends but does not start in~$\inner(L)$, then
		$[\crossrb{b}{\rdraw'}{\bdraw}] = [h(\crossrb{b}{\rdraw}{\bdraw})\negf{e}]$,
		\item\label{itm:type4:none} if~$\bdraw(b)$ neither starts nor ends in~$\inner(L)$, then
		$[\crossrb{b}{\rdraw'}{\bdraw}] = [h(\crossrb{b}{\rdraw}{\bdraw})]$.
	\end{enumerate}
	\begin{figure}
		\centering
		\begin{subfigure}{0.3\textwidth}
			\includegraphics[page=1]{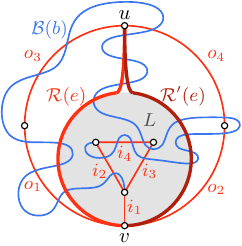}
			\subcaption{}
			\label{subfig:in_in}
		\end{subfigure}
		\begin{subfigure}{0.3\textwidth}
			\includegraphics[page=2]{figures/ex_switch_on_lens.pdf}
			\subcaption{}
			\label{subfig:out_in}
		\end{subfigure}
		\begin{subfigure}{0.3\textwidth}
			\includegraphics[page=3]{figures/ex_switch_on_lens.pdf}
			\subcaption{}
			\label{subfig:out_out}
		\end{subfigure}
		\caption{Let~$\rdraw,\rdraw'$ be plane drawings of a graph~$G$ that pseudo-differ in an edge $e$ (\textcolor{red0}{$\blacksquare$} and \textcolor{darkred}{$\blacksquare$}, thick lines).
		For all other edges~$\tilde{e}\in E(G-e)$, we have $\rdraw(\tilde{e}) = \rdraw'(\tilde{e})$ (\textcolor{red0}{$\blacksquare$}).
		Suppose all edges of~$G$ are oriented from top endpoint to bottom endpoint (and left to right if the $y$-coordinates coincide). Let~$\bdraw(b)$ (\textcolor{signalblue1}{$\blacksquare$}) be a drawing of some edge~$b \in E(G)$.\\
		(\subref{subfig:in_in}) An example where $\bdraw(b)$ starts and ends in~$\inner(L)$ (case \eqref{itm:type4:start_end}) with
		\begin{align*}
		\crossrb{b}{\rdraw}{\bdraw} &= \posf{i}_2 \posf{i}_4 \negf{i}_4 \posf{i}_3\phantom{\posf{e} \negf{e}\posf{e}}\posf{o}_2\negf{o}_4\phantom{\negf{e}}\negf{i}_3\posf{i}_4\negf{e}\posf{e}\phantom{\posf{e}\negf{e}}\negf{e}\posf{e} \phantom{\posf{e}}\posf{o}_4\posf{o}_3\negf{o}_3\posf{o}_1\posf{e}\negf{e}\negf{o}_1\posf{o}_1\posf{e}\posf{i}_2\\
		\crossrb{b}{\rdraw'}{\bdraw} &= \posf{i}_2 \posf{i}_4 \negf{i}_4 \posf{i}_3\posf{e} \negf{e}\posf{e}\posf{o}_2\negf{o}_4\negf{e}\negf{i}_3\posf{i}_4\phantom{\negf{e}\posf{e}}\posf{e}\negf{e}\phantom{\negf{e}\posf{e}} \posf{e}\posf{o}_4\posf{o}_3\negf{o}_3\posf{o}_1\phantom{\posf{e}\negf{e}}\negf{o}_1\posf{o}_1\phantom{\posf{e}}\posf{i}_2\\
		[\posf{e}h(\crossrb{b}{\rdraw}{\bdraw})\negf{e}] &= [\posf{e}\negf{e}\posf{i}_2 \posf{i}_4 \negf{i}_4 \posf{i}_3\posf{e}\posf{o}_2\negf{o}_4\negf{e}\negf{i}_3\posf{i}_4\posf{e}\negf{e}\posf{e}\phantom{a}\negf{e}\posf{e} \phantom{\posf{e}}\posf{o}_4\posf{o}_3\negf{o}_3\posf{o}_1\posf{e}\negf{e}\negf{o}_1\posf{o}_1\posf{e}\negf{e}\posf{i}_2\posf{e}\negf{e}]
		\end{align*}
		(\subref{subfig:out_in}) An example where $\bdraw(b)$ ends but does not start in~$\inner(L)$ (case \eqref{itm:type4:end_not_start}) with
		\begin{align*}
			\crossrb{b}{\rdraw}{\bdraw} &= \negf{o}_2\phantom{\negf{e}}\negf{i}_3\negf{i}_2\\
			\crossrb{b}{\rdraw'}{\bdraw} &= \negf{o}_2\negf{e}\negf{i}_3\negf{i}_2\\
			[h(\crossrb{b}{\rdraw}{\bdraw})\negf{e}] &= [\negf{o}_2\negf{e}\negf{i}_3\negf{i}_2\posf{e}\negf{e}]
			\end{align*}
		(\subref{subfig:out_out}) An example where $\bdraw(b)$ neither starts nor ends in~$\inner(L)$ (case \eqref{itm:type4:none}) with
		\begin{align*} 
			\crossrb{b}{\rdraw}{\bdraw} &= \posf{o}_3\posf{e}\negf{i}_4\negf{i}_2\negf{e} \\
			\crossrb{b}{\rdraw'}{\bdraw} &= \posf{o}_3\phantom{\posf{e}}\negf{i}_4\negf{i}_2\phantom{\negf{e}} \\
			[h(\crossrb{b}{\rdraw}{\bdraw})] &= [\posf{o}_3\posf{e}\negf{e}\negf{i}_4\negf{i}_2\posf{e}\negf{e}]
			\end{align*}}
		\label{fig:switch_on_lens}
	\end{figure}
	By assumption, $\rdraw$ is $\bdraw$-local. In particular, $\crossrb{b}{\rdraw}{\bdraw}$ is local, which by definition means that $[\crossrb{b}{\rdraw}{\bdraw}] \in \gen{N[b]}$.
	First, let us show that $\crossrb{b}{\rdraw'}{\bdraw}$ is local, provided that \eqref{itm:type4:start_end}-\eqref{itm:type4:none} hold.
	In fact, we have $[h(\crossrb{b}{\rdraw}{\bdraw})] \in \gen{N[b],e}$ since~$h$ is a group homomorphism.
	If~$e \in N[b]$, we thus obtain $[\crossrb{b}{\rdraw'}{\bdraw}] \in \gen{N[b]}$ by \eqref{itm:type4:start_end}-\eqref{itm:type4:none}, i.e.,  $\crossrb{b}{\rdraw'}{\bdraw}$ is local.
	Otherwise,~$uv = e \notin N[b]$ and $b = xy$ shares no vertex with~$e = uv$.
	As every edge of $G-\{u,v\}$ lies (together with its endpoints) either strictly inside $L$ or strictly outside $L$, we have either $N[b] \subseteq I$ or $N[b] \subseteq O$.
	If $N[b] \subseteq I$, then $\bdraw(b)$ starts and ends in $\inner(L)$.
	Let~$w$ be the reduction of $\crossrb{b}{\rdraw}{\bdraw}$ and write $w= \pnfac{x}_1 \pnfac{x}_2 \dots \pnfac{x}_t$ where each~$\pnfac{x}_i$ denotes a factor.
	As we have $\pnfac{x}_i \in \gen{N[b]}$ for~$i=1,\dots,t$, and $N[b] \subseteq I$, we obtain by \eqref{itm:type4:start_end}
	\[
		[\crossrb{b}{\rdraw'}{\bdraw}] = [\posf{e}h(\crossrb{b}{\rdraw}{\bdraw})\negf{e}] = [\posf{e}h(w)\negf{e}] = [\posf{e}\left(\prod_{i=1}^t \negf{e} \pnfac{x}_i \posf{e}\right) \negf{e}] = [w].
	\]
	Thus, $[\crossrb{b}{\rdraw'}{\bdraw}] = [w] = [\crossrb{b}{\rdraw}{\bdraw}] \in \gen{N[b]}$, i.e. $\crossrb{b}{\rdraw'}{\bdraw}$ is local.
	If $N[b] \subseteq O$, then $\bdraw(b)$ neither starts nor ends in $\inner(L)$. 
	A similar argument as above using \eqref{itm:type4:none} shows $[\crossrb{b}{\rdraw'}{\bdraw}] = [\crossrb{b}{\rdraw}{\bdraw}]$. As  $[\crossrb{b}{\rdraw}{\bdraw}] \in \gen{N[b]}$, we see that $\crossrb{b}{\rdraw'}{\bdraw}$ is local.

	It remains to prove \eqref{itm:type4:start_end}-\eqref{itm:type4:none}.
	The crossing words~$\crossrb{b}{\rdraw}{\bdraw}$ and $\crossrb{b}{\rdraw'}{\bdraw}$ only differ at positions where~$\bdraw(b)$ enters or leaves $\inner(L)$, see \cref{fig:switch_on_lens} for examples.
	Let us see how we can obtain $\crossrb{b}{\rdraw'}{\bdraw}$ from $\crossrb{b}{\rdraw}{\bdraw}$, considering both crossing words as elements of~$\gen{E(G)}$.
	Whenever~$\bdraw(b)$ enters $\inner(L)$ through $\rdraw(e)$ there is a factor $\posf{e}$ in $\crossrb{b}{\rdraw}{\bdraw}$ that does not appear at the corresponding position in $\crossrb{b}{\rdraw'}{\bdraw}$.
	As elements of~$\gen{E(G)}$, this is equivalent to adding a factor~$\negf{e}$ to $\crossrb{b}{\rdraw}{\bdraw}$ at this position to obtain $\crossrb{b}{\rdraw'}{\bdraw}$.
	Whenever~$\bdraw(b)$ enters $\inner(L)$ through $\rdraw'(e)$ there is a factor $\negf{e}$ in $\crossrb{b}{\rdraw'}{\bdraw}$ that does not appear at this position in $\crossrb{b}{\rdraw}{\bdraw}$.
	This also corresponds to adding a factor~$\negf{e}$ to $\crossrb{b}{\rdraw}{\bdraw}$ to obtain $\crossrb{b}{\rdraw'}{\bdraw}$.
	Similarly, we see that leaving~$\inner(L)$ corresponds to adding a factor~$\posf{e}$ to $\crossrb{b}{\rdraw}{\bdraw}$ to obtain $\crossrb{b}{\rdraw'}{\bdraw}$.
	That is, in order to obtain $\crossrb{b}{\rdraw'}{\bdraw}$ from  $\crossrb{b}{\rdraw}{\bdraw}$, we need to add a factor~$\negf{e}$ whenever~$\bdraw(b)$ enters~$\inner(L)$, and a factor~$\posf{e}$ whenever $\bdraw(b)$ leaves~$\inner(L)$.
	As this behavior is simulated by the group homomorphism~$h$ (up to equivalence of words) we obtain \eqref{itm:type4:start_end}-\eqref{itm:type4:none}.
\end{proof}

If~$\rdraw'$ can be obtained from~$\rdraw$ by redrawing a single edge~$e$, we can split this redrawing step by \cref{lem:seq_differ_uncrossed_lens} into a sequence of plane drawings~$\rdraw = \rdraw_1, \rdraw_2, \dots, \rdraw_t = \rdraw'$ such that $\rdraw_i$ and~$\rdraw_{i+1}$ pseudo-differ in~$e$ for~$i =1, \dots, t-1$.
Applying \cref{lem:redraw_lens} for each step, we get that if~$\rdraw$ is $\bdraw$-local, so is~$\rdraw'$.
In fact, the same holds for any two plane drawings~$\rdraw$ and~$\rdraw'$ where $\rdraw$ can be reconfigured into~$\rdraw'$.
\begin{corollary}
\label{cor:reconf_preserves_local}
	Suppose $\rdraw,\rdraw',\bdraw$ are plane drawings of a graph~$G$ such that $\rdraw$ can be reconfigured into~$\rdraw'$.
	If $\rdraw$ is $\bdraw$-local, then so is $\rdraw'$.
\end{corollary}

It follows that each drawing~$\rdraw$ that can be reconfigured into $\bdraw$ is $\bdraw$-local, which corresponds to one direction of the equivalence claimed in \cref{thm:char-comp-flip-graph}.

\begin{corollary}
    \label{cor:local_necc}
	Let $\rdraw$ and $\bdraw$ be plane drawings of a graph~$G$.
	If $\rdraw$ can be reconfigured into~$\bdraw$, then $\rdraw$ is $\bdraw$-local.
\end{corollary}
\begin{proof}
	All crossing words between~$\bdraw$ and~$\bdraw$ itself are trivial, that is $[\crossrb{b}{\bdraw}{\bdraw}] = [\varepsilon] \in \gen{N[b]}$ for every edge~$b \in E(G)$.
	In particular, $\bdraw$ is $\bdraw$-local, and therefore every drawing~$\rdraw$ that can be reconfigured into~$\bdraw$ is $\bdraw$-local by \cref{cor:reconf_preserves_local}.
\end{proof}

\begin{figure}
    \centering
    \begin{subfigure}{0.32\textwidth}
        \includegraphics[page=1]{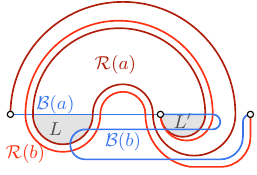}
        \caption{}
        \label{subfig:R-uncrossed}
    \end{subfigure}
    \begin{subfigure}{0.32\textwidth}
        \includegraphics[page=2]{figures/ex_switch_on_R-uncrossed_lens.pdf}
        \caption{}
        \label{subfig:R-uncrossed_no-vertex}
    \end{subfigure}
    \begin{subfigure}{0.32\textwidth}
        \includegraphics[page=3]{figures/ex_switch_on_R-uncrossed_lens.pdf}
        \caption{}
        \label{subfig:R-uncrossed_vertex}
    \end{subfigure}
    \caption{ 
        (\subref{subfig:R-uncrossed}) Two plane drawings~$\rdraw$ (\textcolor{darkred}{$\blacksquare$} and \textcolor{red0}{$\blacksquare$}) and~$\bdraw$ (\textcolor{signalblue1}{$\blacksquare$}) of a path on two edges~$a$ and~$b$. 
        Two $\rdraw$-uncrossed lenses (\textcolor{gray3}{$\blacksquare$}) of the drawing~$\Gamma(\rdraw,\bdraw)$ are highlighted. (\subref{subfig:R-uncrossed_no-vertex}) Switching on the $\rdraw$-uncrossed lens~$L$, we obtain the drawing~$\rdraw_L$ (\textcolor{darkred}{$\blacksquare$} and \textcolor{red0}{$\blacksquare$}) from~$\rdraw$. (\subref{subfig:R-uncrossed_vertex}) Switching on the $\rdraw$-uncrossed lens~$L'$ yields the drawing~$\rdraw_{L'}$ (\textcolor{darkred}{$\blacksquare$} and \textcolor{red0}{$\blacksquare$}). }
    \label{fig:R-uncrossed}
\end{figure}

The other direction of \cref{thm:char-comp-flip-graph} claims that every $\bdraw$-local drawing $\rdraw$ can be reconfigured into $\bdraw$.
So suppose that~$\rdraw$ is $\bdraw$-local.
We need to construct a sequence of drawings~$\rdraw_1, \dots, \rdraw_t$ with $\rdraw= \rdraw_1$ and $\rdraw_t = \bdraw$ where~$\rdraw_{i+1}$ can be obtained from~$\rdraw_i$ by redrawing a single edge for $i = 1, \dots, t-1$.
Recall that a lens $L$ in $\Gamma(\rdraw,\bdraw)$ is a region with two poles $p,p'$ bounded by a $p$-$p'$-subcurve of $\rdraw(e)$ and a $p$-$p'$-subcurve of $\bdraw(e')$ for some edges $e,e'$ in $G$.
Moreover,~$L$ is $\rdraw$-uncrossed if the subcurve of $\bdraw(e')$ contains no crossing of $\Gamma(\rdraw,\bdraw)$ in its interior.
Switching on $L$ is the step that redraws $\rdraw(e)$ locally around $L$ so as to closely follow the subcurve of $\bdraw(e')$ between $p$ and $p'$.
By \cref{obs:prop_swichting_on_lens}, the resulting drawing $\rdraw_L$ has fewer crossings with $\bdraw$, provided there is at least one crossing on $L$, i.e., on the subcurve of $\rdraw(e)$ (possibly a pole).
See \cref{fig:R-uncrossed} for an illustrating example.

\begin{figure}
	\centering
	\begin{subfigure}{0.3\textwidth}
		\includegraphics[page=2]{figures/simp.pdf}
		\caption{Zero poles in $V(G)$.}
		\label{subfig:zero-vertex-poles}
	\end{subfigure}\quad
	\begin{subfigure}{0.3\textwidth}
		\includegraphics[page=3]{figures/simp.pdf}
		\caption{One pole in $V(G)$.}
		\label{subfig:one-vertex-pole}
	\end{subfigure}\quad
	\begin{subfigure}{0.3\textwidth}
		\includegraphics[page=1]{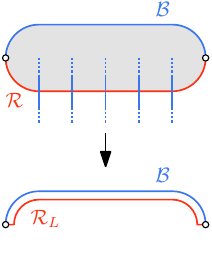}
		\caption{Two poles in $V(G)$.}
		\label{subfig:two-vertex-poles}
	\end{subfigure}
	\caption{Switching on an $\rdraw$-uncrossed lens $L$ (\textcolor{gray3}{$\blacksquare$}) in $\Gamma(\rdraw,\bdraw)$ to obtain $\rdraw_L$.}
	\label{fig:simp}
\end{figure}

For each step $i$ in our redrawing sequence $\rdraw = \rdraw_1, \dots, \rdraw_t = \bdraw$ with $i = 1,\ldots,t-1$, we shall identify an $\rdraw_i$-uncrossed lens $L$ in $\Gamma(\rdraw_i,\bdraw)$ and take $\rdraw_{i+1}$ as the drawing obtained from $\rdraw_i$ by switching on $L$.
The crucial observation is that one can identify an $\rdraw_i$-uncrossed lens whose boundary consists in part of a subcurve of $\bdraw(b)$ by the structure of the crossing word $\crossrb{b}{\rdraw_i}{\bdraw}$ of $b$.
Recall that each of the two poles $p,p'$ of a lens is either a vertex of~$G$ or a crossing of $\Gamma(\rdraw_i,\bdraw)$.
In particular, every lens has either zero, one, or two poles in~$V(G)$.
See \cref{fig:simp} for illustrations.

\begin{itemize}
    \item An $\rdraw_i$-uncrossed lens in $\Gamma(\rdraw_i,\bdraw)$ with zero poles in $V(G)$ corresponds to a blue edge $b$ whose crossing word contains the factors $\negf{a}$ and $\posf{a}$ for the same edge $a$ next to each other, i.e., $\crossrb{b}{\rdraw_i}{\bdraw} = w \posf{a}\negf{a} w'$ or $\crossrb{b}{\rdraw_i}{\bdraw} = w \negf{a}\posf{a} w'$ for some $w,w' \in \gen{E(G)}$.
    \item An $\rdraw_i$-uncrossed lens in $\Gamma(\rdraw_i,\bdraw)$ with one pole in $V(G)$ corresponds to a blue edge $b=uv$ such that the first factor $\pnfac{a}$ in $\crossrb{b}{\rdraw_i}{\bdraw}$ belongs to an edge $a$ incident to $u$, or the last factor $\pnfac{a}$ in $\crossrb{b}{\rdraw_i}{\bdraw}$ belongs to an edge $a$ incident to $v$.
    \item An $\rdraw_i$-uncrossed lens in $\Gamma(\rdraw_i,\bdraw)$ with two poles in $V(G)$ corresponds to a blue edge $b$ with $\crossrb{b}{\rdraw_i}{\bdraw} = \varepsilon$. 
\end{itemize}

There is an $\rdraw_i$-uncrossed lens in $\Gamma(\rdraw_i,\bdraw)$ with zero poles in $V(G)$ as long as at least one crossing word~$\crossrb{b}{\rdraw_i}{\bdraw}$ is not reduced, see \cref{subfig:zero-vertex-poles}.
If an edge $b$ has a crossing word $\crossrb{b}{\rdraw_i}{\bdraw} = \varepsilon$ and $\rdraw_i(b)$ contains crossings, there is an $\rdraw_i$-uncrossed lens in $\Gamma(\rdraw_i,\bdraw)$ with two poles in~$V(G)$, see \cref{subfig:two-vertex-poles}.
Thirdly, if an edge $b = uv$ has a reduced crossing word $\crossrb{b}{\rdraw_i}{\bdraw} \neq \varepsilon$, then, since $\rdraw_i$ is $\bdraw$-local, every factor~$\pnfac{a}$ in $\crossrb{b}{\rdraw_i}{\bdraw}$ corresponds to an edge $a \in N[b]$, i.e., an edge incident to $u$ or an edge incident to~$v$.
If the first factor~$\pnfac{a}$ in $\crossrb{b}{\rdraw_i}{\bdraw}$ corresponds to an edge $a$ incident to $u$, or the last factor~$\pnfac{a}$ in $\crossrb{b}{\rdraw_i}{\bdraw}$ corresponds to an edge $a$ incident to $v$, there is an $\rdraw_i$-uncrossed lens in~$\Gamma(\rdraw_i,\bdraw)$ with one pole in $V(G)$, see \cref{subfig:one-vertex-pole}.

To summarize, whenever $\Gamma(\rdraw_i,\bdraw)$ contains an $\rdraw_i$-uncrossed lens with a crossing, we can redraw an edge in $\rdraw_i$ to obtain a drawing $\rdraw_{i+1}$ that has fewer crossings with $\bdraw$ by \cref{obs:prop_swichting_on_lens}.
By \cref{cor:reconf_preserves_local}, if $\rdraw_i$ is $\bdraw$-local, then also $\rdraw_{i+1}$ is $\bdraw$-local.

\begin{corollary}
\label{obs:simp_steps}
    Let~$\rdraw,\bdraw$ be two plane drawings of a graph~$G$ and assume~$\rdraw$ is $\bdraw$-local.
    If~$\Gamma(\rdraw,\bdraw)$ contains an $\rdraw$-uncrossed lens with at least one crossing on its boundary, then there exists a plane drawing~$\rdraw'$ of~$G$ that can be obtained by redrawing a single edge and 
    \begin{enumerate}[(i)]
        \item $\rdraw'$ is $\bdraw$-local,
        \item $\crs(\rdraw',\bdraw) < \crs(\rdraw,\bdraw)$,
        \item $\rdraw'$ can be computed in polynomial time given a planarization of~$\Gamma(\rdraw,\bdraw)$.
    \end{enumerate}
\end{corollary}

Next, we show that if $\rdraw_i$ is $\bdraw$-local and $\crs(\rdraw_i,\bdraw) \geq 1$, then $\Gamma(\rdraw_i,\bdraw)$ contains at least one $\rdraw_i$-uncrossed lens with a crossing.

\begin{proposition}
\label{prop:no_simp_then_plane}
	Let~$\rdraw,\bdraw$ be two plane drawings of a graph~$G$ and assume~$\rdraw$ is $\bdraw$-local.
    If $\Gamma(\rdraw,\bdraw)$ contains a crossing, then $\Gamma(\rdraw,\bdraw)$ contains an $\rdraw$-uncrossed lens with a crossing on its boundary.
\end{proposition}
\begin{proof}
    Assume, for the sake of contradiction, that $\Gamma(\rdraw,\bdraw)$ contains no $\rdraw$-uncrossed lens with a crossing on its boundary but there is at least one crossing between a red and a blue edge.
    Based on the drawing $\Gamma(\rdraw,\bdraw)$, we build an auxiliary graph $H$ together with a plane drawing $\Gamma_H$ of $H$.
    However, we shall argue that $H$ has too many edges to be planar, which is the desired contradiction.

    Consider the subgraph~$G'$ of $G$ formed by the edges~$e = uv$ with $\crossrb{uv}{\rdraw}{\bdraw} \neq \varepsilon$.
    We first show the following for every edge~$uv \in E(G')$:
    \begin{enumerate}[(i)]
        \item\label{itm:factors_inc} all factors of $\crossrb{uv}{\rdraw}{\bdraw}$ belong to edges in $G$ that are incident to $u$ or $v$, 
        \item\label{itm:factors_first_last} the first factor of $\crossrb{uv}{\rdraw}{\bdraw}$ belongs to an edge $\rdraw(xv)$ with $xv \in E(G)$ for some $x \in V(G) - \{u\}$ and the last factor of $\crossrb{uv}{\rdraw}{\bdraw}$ belongs to an edge $\rdraw(uy)$ with $uy \in E(G)$ for some $y \in V(G) - \{v\}$, and
        \item\label{itm:edges_in_Gp} both $xv$ and $uy$ are edges in $E(G')$.
    \end{enumerate}
    Since $\Gamma(\rdraw,\bdraw)$ contains no $\rdraw$-uncrossed lens with zero poles in $V(G)$, the crossing word $\crossrb{uv}{\rdraw}{\bdraw}$ is reduced and \eqref{itm:factors_inc} follows.
    Since $\Gamma(\rdraw,\bdraw)$ contains no $\rdraw$-uncrossed lens with one pole in $V(G)$, \eqref{itm:factors_first_last} follows.
    Since~$\Gamma(\rdraw,\bdraw)$ contains no $\rdraw$-uncrossed lens with two poles in $V(G)$ and some crossing on the segment in $\rdraw$, we obtain \eqref{itm:edges_in_Gp}.

    To construct $H$ and $\Gamma_H$, take the red drawing of $G'$, but subdivide every edge $uv \in E(G')$ by placing a new vertex $s_{uv}$ onto $\rdraw(uv)$.
    So the vertex-set of $H$ is the union of $V(G')$ and the set of all subdivision vertices $\{s_{uv} \setmid uv \in E(G')\}$.
    For every edge $uv \in E(G')$, $H$ contains two edges $\{u,s_{uv}\}$ and $\{v,s_{uv}\}$, which are drawn in $\Gamma_H$ along $\rdraw(uv)$.
    See \cref{fig:aux_H} for an illustration.
    By \eqref{itm:factors_first_last}, for every edge~$uv \in E(G')$, the first factor on $\crossrb{uv}{\rdraw}{\bdraw} \neq \varepsilon$ corresponds to an edge~$xv$, the last to an edge~$uy$. 
    Add to $H$ the two edges $\{u,s_{xv}\}$ and $\{v,s_{uy}\}$, which are drawn in $\Gamma_H$ along $\bdraw(uv)$.
    As we take only the part of $\bdraw(uv)$ between~$u$ and the first crossing with $\rdraw$ and between the last crossing with $\rdraw$ and $v$, the resulting drawing $\Gamma_H$ of $H$ has indeed no crossings.

    \begin{figure}
		\centering
		\begin{subfigure}[t]{0.45\textwidth}
			\includegraphics[page=1]{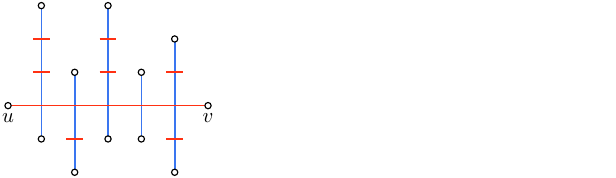}
			\caption{}
			\label{subfig:G_part}
		\end{subfigure}
		\begin{subfigure}[t]{0.45\textwidth}
			\includegraphics[page=3]{figures/ex_graph_H.pdf}
			\caption{}
			\label{subfig:aux_H}
		\end{subfigure}
		\caption{Constructing from $\Gamma(\rdraw,\bdraw)$ (\subref{subfig:G_part}) the drawing $\Gamma_H$ of the auxiliary graph $H$ (\subref{subfig:aux_H}).}
        \label{fig:aux_H}
	\end{figure}

    The graph $H$ is bipartite, with $V(G')$ and $\{s_{uv} \setmid uv \in E(G')\}$ being the bipartition classes, and we have
    \begin{equation}
        \abs{V(H)} = \abs{V(G')} + \abs{E(G')} \quad \text{and} \quad \abs{E(H)} = 2\abs{E(G')} + 2\abs{E(G')} = 4\abs{E(G')}.\label{eq:H-graph}
    \end{equation}
        
    Note that $H$ may contain pairs of parallel edges.
    There are two parallel edges between a vertex $v \in V(G')$ and a subdivision vertex $s_{xy}$ if both $\bdraw(vx)$ and $\bdraw(vy)$ have their first crossing (seen from $v$) with $\rdraw(xy)$.
    In fact, every parallel pair has this structure by \eqref{itm:factors_inc}.
    In particular, no parallel pair involves an edge of the form $\{u,s_{uv}\}$ (resulting from the subdivision of a red edge~$\rdraw(uv)$), and there are no three pairwise parallel edges.
    So for every $v \in V(G')$ if $p_v$ denotes the number of parallel pairs of the form $\{v,s_{xy}\}$, then $p_v \leq \floor{\deg_{G'}(v)/2}$.
    
    Assume that there is a vertex $v \in V(G')$ with $\deg_{G'}(v) = 2$, such that $H$ contains a parallel pair between $v$ and $s_{xy}$, see \cref{subfig:ex_H_deg_2_Gamma}.
    Recall that we thus have blue edges $\bdraw(vx)$ and $\bdraw(vy)$ whose first crossing (seen from $v$) is with a red edge~$\rdraw(xy)$.
    In particular, $vx,vy \in E(G')$ (by definition of~$G'$) and $xy \in E(G')$ by \eqref{itm:edges_in_Gp}. 
    Thus, the vertices $v,x,y$ form a triangle in $G'$, and~$H$ contains its subdivision, i.e., the $6$-cycle $(v,s_{vx},x,s_{xy},y,s_{vy})$, see \cref{fig:deg_2}.
    \begin{figure}
        \centering
        \begin{subfigure}{0.45\textwidth}
            \includegraphics[page=4]{figures/ex_graph_H.pdf}
            \caption{}
            \label{subfig:ex_H_deg_2_Gamma}
        \end{subfigure}
        \begin{subfigure}{0.45\textwidth}
            \includegraphics[page=5]{figures/ex_graph_H.pdf}
            \caption{}
            \label{subfig:ex_H_deg_2_Hp}
        \end{subfigure}
        \caption{Suppose there is a vertex~$v \in V(G')$ with only two neighbors~$x,y \in V(G')$. (\subref{subfig:ex_H_deg_2_Gamma}) The drawing~$\Gamma(\rdraw,\bdraw)$.  (\subref{subfig:ex_H_deg_2_Hp}) The corresponding subgraph in~$H$.}
        \label{fig:deg_2}
    \end{figure}
    By assumption,~$H$ contains the parallel pair $\{v,s_{xy}\}$.
    Moreover,~$H$ contains the edge $\{x,s_{vy}\}$ corresponding to a part of $\bdraw(xv)$ by \eqref{itm:factors_first_last} as $v$ has only one other incident edge $vy$ in $E(G')$.
    Symmetrically, $H$ contains the edge $\{y,s_{vx}\}$.
    Hence $H$ contains $K_{3,3}$ on vertex-set $\{v,x,y,s_{vx},s_{xy},s_{vy}\}$, which contradicts that $H$ is planar.

    Hence, we may assume that for every parallel pair $\{v,s_{xy}\}$ in $H$ the vertex $v$ has degree at least~$3$ in $G'$.
    Since $\floor{k/2} \leq k-2$ for every $k \geq 3$, it follows that for every $v \in V(G')$ we have $p_v \leq \deg_{G'}(v) - 2$.
    Taking a subgraph $H'$ of $H$ by removing one edge from each parallel pair, we get with~\eqref{eq:H-graph} that
    \begin{align*}
        \abs{V(H')} &= \abs{V(G')} + \abs{E(G')} \quad \text{and} \\
        \abs{E(H')} &= \abs{E(H)} - \sum_{v \in V(G')} p_v \geq 4\abs{E(G')} - \sum_{v \in V(G')} (\deg_{G'}(v) - 2) = 2\abs{E(G')}+2\abs{V(G')},
    \end{align*}
    which is a contradiction to the planarity of $H'$, since the number of edges in every simple planar bipartite graph is strictly less than twice its number of vertices.
\end{proof}

In every step $i$, we find an $\rdraw_i$-uncrossed lens $L$ with a crossing (as long as such a lens exists) and take $\rdraw_{i+1}$ as the result of switching on $L$.
This yields by \cref{obs:simp_steps} a sequence of $\bdraw$-local drawings~$\rdraw = \rdraw_1, \dots, \rdraw_k$ with $\crs(\rdraw_i,\bdraw) > \crs(\rdraw_{i+1},\bdraw)$ for each~$i < k$.
Then $\Gamma(\rdraw_k,\bdraw)$ contains no crossings by \cref{prop:no_simp_then_plane}.
Thus, for every edge $e$, in a single redrawing step, we can delete the edge~$\rdraw_k(e)$ in~$\rdraw_k$ and insert~$\bdraw(e)$ instead, to eventually obtain $\bdraw$.

\begin{corollary}
\label{cor:local_implies_redrawable}
	Let~$\rdraw,\bdraw$ be two plane drawings of a graph~$G$.
	If~$\rdraw$ is $\bdraw$-local, then $\rdraw$ can be reconfigured into $\bdraw$ in at most $\abs{E(G)}+\crs(\rdraw,\bdraw)$ steps.
\end{corollary}

\begin{corollary}
\label{cor:compute_redrawing_sequence}
	Let~$\rdraw,\bdraw$ be two plane drawings of a graph~$G$.
	If $\rdraw$ can be reconfigured into~$\bdraw$, a redrawing sequence~$\rdraw = \rdraw_1, \dots, \rdraw_k = \bdraw$ with $k \leq \abs{E(G)}+\crs(\rdraw,\bdraw)$ can be computed in polynomial time.
\end{corollary}

\cref{thm:char-comp-flip-graph} now follows from \cref{cor:local_implies_redrawable,cor:local_necc}.
In order to decide whether a plane drawing~$\rdraw$ can be reconfigured into~$\bdraw$, it thus suffices to check whether~$\rdraw$ is $\bdraw$-local.
Given the (labeled) planarization of~$\Gamma(\rdraw,\bdraw)$ (where the parts of edges are labeled according to whether they belong to~$\rdraw$ or~$\bdraw$ and where all vertices corresponding to crossings are marked), we can compute all crossing words~$\crossrb{b}{\rdraw}{\bdraw}$ in linear time. 
With a stack, we can easily decide whether $[\crossrb{b}{\rdraw}{\bdraw}] \in \gen{N[b]}$: write $\crossrb{b}{\rdraw}{\bdraw} = \pnfac{x}_1 \pnfac{x}_2 \dots \pnfac{x}_t$ with $x_i \in E(G)$ for each $i$.
Let~$S$ be an empty stack. Now consider the factors~$\pnfac{x}_i$ in order. 
If $\pnfac{x}_i = \posf{x}_i$ (respectively $\pnfac{x}_i = \negf{x}_i$) and the top element of~$S$ is its inverse~$\negf{x}_i$ (respectively $\posf{x}_i$) delete the top element of~$S$. Otherwise, push $\pnfac{x}_i$ on~$S$.
The crossing word $\crossrb{b}{\rdraw}{\bdraw}$ is local if and only if after processing all~$\pnfac{x}_i$, the stack~$S$ only contains factors corresponding to elements of~$N[b]$.

\begin{corollary}
\label{cor:polytime}
	Let~$\rdraw,\bdraw$ be two plane drawings of a graph~$G$.
	Given the (labeled) planarization of~$\Gamma(\rdraw,\bdraw)$, it can be decided in time~$\mathcal{O}(\abs{V(G)} + \abs{E(G)}+\crs(\rdraw,\bdraw))$ whether~$\rdraw$ can be reconfigured into~$\bdraw$.
\end{corollary}

Let us mention that the number $|E(G)| + \crs(\rdraw,\bdraw)$ of redrawing steps given by \cref{cor:local_implies_redrawable} is sometimes necessary, up to a factor of~$4$:
Clearly, for each edge~$e \in E(G)$ with $\rdraw(e) \neq \bdraw(e)$ at least one redrawing step is needed.
Further, there are drawings~$\rdraw,\bdraw$ on just two edges, where every redrawing sequence has $\Omega(\crs(\rdraw,\bdraw))$ steps.

\begin{proposition}
\label{prop:lower_bound_steps}
	For every~$k \geq 2$, there are plane drawings~$\rdraw_k,\bdraw$ of a matching~$M$ on two edges~$a,b$ such that~$\crs(\rdraw_k,\bdraw) = 4(k-2)+2$ and $\rdraw_k$ can be reconfigured into~$\bdraw$, yet every redrawing sequence consists of at least~$k$ redrawing steps.
\end{proposition}
\begin{proof}
	We construct the drawing~$\rdraw_k$ inductively. 
	For~$k\leq 3$, consider the drawings~$\rdraw_k$ and~$\bdraw$ represented in \cref{fig:snails}.
	For~$k \in \N$, the drawing~$\rdraw_{k+1}$ is obtained from~$\rdraw_k$ by redrawing the subcurve of~$\rdraw_k$ marked in \textcolor{gray3}{$\blacksquare$} so that it winds once around each endpoint of the other edge $e \in \set{a,b}$, for which $\rdraw_{k+1}(e) = \rdraw_k(e)$, see \cref{fig:snails}.
	
	In the drawing~$\rdraw_{2t}$, the edge~$\rdraw_{2t}(a)$ winds~$t$ times around each endpoint, the same holds for~$\rdraw_{2t}(b)$.
	In~$\rdraw_{2t+1}$, the edge~$\rdraw_{2t+1}(a)$ winds~$t+1$ times around each endpoint, for~$\rdraw_{2t+1}(b)$ this number is~$t$.
	Redrawing an edge of~$\rdraw_{k}(e)$ reduces the number of times the edge~$e$ winds around each endpoint by at most one as the redrawn edge may not intersect~$\rdraw_k(e')$ with~$e' \neq e$.
	Thus, at least~$k$ redrawing steps are necessary to obtain~$\bdraw$ from~$\rdraw_k$.
	\begin{figure}
		\centering
		\savebox{\imagebox}{\includegraphics[page=13]{figures/ex_snail.pdf}}
		\begin{subfigure}[t]{0.18\textwidth}
			\centering
			\centering\raisebox{\dimexpr.5\ht\imagebox-.5\height}{\includegraphics[page=10]{figures/ex_snail.pdf}}
			\caption{$k=1$}
		\end{subfigure}
		\begin{subfigure}[t]{0.2\textwidth}
			\centering
			\centering\raisebox{\dimexpr.5\ht\imagebox-.5\height}{\includegraphics[page=11]{figures/ex_snail.pdf}}
			\caption{$k=2$}
		\end{subfigure}
		\begin{subfigure}[t]{0.2\textwidth}
			\centering
			\centering\raisebox{\dimexpr.5\ht\imagebox-.5\height}{\includegraphics[page=12]{figures/ex_snail.pdf}}
			\caption{$k=3$}
		\end{subfigure}
		\begin{subfigure}[t]{0.2\textwidth}
			\centering
			\centering\usebox{\imagebox}
			\caption{$k=4$}
		\end{subfigure}
		\caption{Plane drawings~$\rdraw_k$ (\textcolor{red0}{$\blacksquare$} and \textcolor{darkred}{$\blacksquare$}) and $\bdraw$ (\textcolor{signalblue1}{$\blacksquare$}) of a matching on two edges~$a$ and~$b$. For $k\in \N$, the drawing~$\rdraw_ {k+1}$ is obtained from~$\rdraw_k$ by redrawing the subcurve of~$\rdraw_k$ marked in \textcolor{gray3}{$\blacksquare$} so that it winds once around each vertex.}
		\label{fig:snails}
	\end{figure}
\end{proof}

\section{Discussion}
\label{sec:discussion}

\subparagraph{Redrawing Sequences.}
\cref{thm:char-comp-flip-graph} provides a property with which we can decide in linear time whether a plane drawing~$\rdraw$ of a graph~$G$ can be reconfigured into another drawing~$\bdraw$ of~$G$, see \cref{cor:polytime}. 
In fact, our approach also yields a polynomial-time algorithm which computes such a redrawing sequence~$\rdraw_1, \dots, \rdraw_k$ with $\rdraw_1 = \rdraw$ and~$\rdraw_k = \bdraw$ (if it exists) by iteratively finding and switching on an $\rdraw_i$-uncrossed lens in $\Gamma(\rdraw_i,\bdraw)$.
Further, there are examples where the number~$k$ of steps is optimal up to a factor of~$4$, see \cref{prop:lower_bound_steps}.
However, finding a shortest redrawing sequence remains open.

\begin{question}
	Given two plane drawings~$\rdraw,\bdraw$ of a graph~$G$ and $k \in \N$, is it $\NP$-hard to decide whether~$\rdraw$ can be reconfigured into~$\bdraw$ in at most~$k$ redrawing steps?
\end{question}

\begin{question}[Happy Edge Property]
	Let~$\rdraw$ and~$\bdraw$ be two plane drawings of a graph~$G$ with $\rdraw(e) = \bdraw(e)$ for some edge~$e \in E(G)$ and assume $\rdraw$ can be reconfigured into~$\bdraw$. 
	Let~$\rdraw_1, \dots, \rdraw_k$ be a shortest redrawing sequence with~$\rdraw_1 = \rdraw$, $\rdraw_k = \bdraw$.
	Is~$\rdraw_i(e) = \rdraw(e)$ for every $i \leq k$?
\end{question}

\subparagraph{Surfaces of larger genus.}
The sphere (which for drawing purposes has almost the same properties as the plane) is the closed surface of genus~$0$. 
Recall that not all plane drawings of a matching~$M$ on two edges can be reconfigured into one another on the sphere, see \cref{fig:none_reconfigurable}.
However, on the torus, any two crossing-free drawings of~$M$ can be reconfigured into one another \cite[Theorem~4.1]{ItoRerouting2025}. 
In fact, this holds even when~$M$ is a forest \cite[Theorem~1]{brandReroutingCurvesSurfaces2026}. 
On the other hand, for every surface there are two crossing-free drawings~$\rdraw,\bdraw$ with the same rotation system of some graph~$G$ such that~$\rdraw$ cannot be reconfigured into~$\bdraw$ \cite[Theorem~11]{brandReroutingCurvesSurfaces2026}.

\begin{question}
	Given two crossing-free drawings~$\rdraw,\bdraw$ on the torus of a graph~$G$, can it be decided in polynomial time
	whether~$\rdraw$ can be reconfigured into~$\bdraw$?
\end{question}

The property of a crossing-free drawing~$\rdraw$ on the torus of being $\bdraw$-local is not preserved when redrawing a single edge (matchings provide an example, see \cref{fig:none_reconfigurable,fig:torus}). 
\begin{figure}
	\centering
	\begin{subfigure}{0.22\textwidth}
		\centering
		\includegraphics[page=9]{figures/ex_torus.pdf}
		\caption{}
		\label{subfig:torus-1}
	\end{subfigure}\quad
	\begin{subfigure}{0.22\textwidth}
		\centering
		\includegraphics[page=10]{figures/ex_torus.pdf}
		\caption{}
	\end{subfigure}\quad
	\begin{subfigure}{0.22\textwidth}
		\centering
		\includegraphics[page=11]{figures/ex_torus.pdf}
		\caption{}
	\end{subfigure}\quad
	\begin{subfigure}{0.22\textwidth}
		\centering
		\includegraphics[page=12]{figures/ex_torus.pdf}
		\caption{}
		\label{subfig:torus-4}
	\end{subfigure}
	\caption{Crossing-free drawings~$\rdraw_i$ (\textcolor{darkred}{$\blacksquare$} and \textcolor{red0}{$\blacksquare$}) and~$\bdraw$ (\textcolor{signalblue1}{$\blacksquare$}) of a matching on two edges~$a$ and~$b$ on the torus.
	The torus is represented as a square where opposite sides are identified (\textcolor{gray3}{$\blacksquare$}).
	The drawing~$\rdraw_1$ can be reconfigured into~$\bdraw$ as shown by the redrawing sequence~$\rdraw_1,\rdraw_2,\rdraw_3,\rdraw_4,\bdraw$ represented in (\subref{subfig:torus-1})-(\subref{subfig:torus-4}).}
	\label{fig:torus}
\end{figure}
Yet, is there a similar structural property that can be verified in polynomial time and witnesses whether a crossing-free drawing~$\rdraw$ on the torus can be reconfigured into a drawing~$\bdraw$?
Is there such a property for every surface?

\bibliographystyle{plainurl}
\bibliography{references.bib}

\end{document}